\documentclass[twocolumn,showpacs,preprintnumbers]{revtex4-2}
\usepackage{amsfonts}
\usepackage{amssymb}
\usepackage{amsmath}
\usepackage{graphicx}
\usepackage{dcolumn}
\usepackage{bm}
\usepackage{color}
\usepackage{braket}
\usepackage[colorlinks=true, allcolors=blue]{hyperref}
\usepackage{appendix}

\begin{document}
	
	\title{Exponential and super-Heisenberg scaling of the Rabi-Hubbard model in the large atomic-splitting limit}
	\author{Jun-Ling Wang$^{1}$ }
	\author{Qing-Hu Chen$^{1,2,3,}$}
	\email{qhchen@zju.edu.cn}
	\affiliation{$^{1}$ Zhejiang Key Laboratory of Micro-Nano Quantum Chips and Quantum
		Control, School of Physics, Zhejiang University, Hangzhou 310027, China\\
        $^{2}$ Institute for Advanced Study in Physics, Zhejiang University, Hangzhou 310027, China\\$^{3}$Collaborative Innovation Center of Advanced Microstructures, Nanjing University, Nanjing 210093, China}
	
	\date{\today}
    
    \begin{abstract}
        We study critical quantum metrology in a one-dimensional Rabi–Hubbard model (RHM) and investigate how lattice collectivity modifies critical metrological scaling. In the large atomic-splitting limit, we find that lattice collectivity reshapes the quantum Fisher information (QFI) scaling for cavity-frequency $\omega$ estimation, giving rise to super-Heisenberg scaling with an exponential dependence on photon-number density. For atomic-splitting $\Delta$ estimation, lattice collectivity reduces the QFI scaling exponent with respect to the adiabatic preparation time from four to three, while preserving super-Heisenberg scaling. The exponential scaling for $\omega$ estimation persists at finite frequency ratios over a restricted range of photon-number densities. In the presence of photon loss, the exponential QFI enhancement for cavity-frequency estimation disappears, and the steady-state precision decreases for both parameters. Moreover, lattice collectivity further reduces the resource-scaling exponent for $\Delta$ estimation, while leaving that for $\omega$ estimation unchanged. Our results reveal parameter-dependent metrological scaling in the RHM arising from the interplay of lattice collectivity, criticality, resource constraints, and dissipation, with implications for critical quantum sensing in trapped-ion and superconducting circuit platforms.
    \end{abstract}
    
    \maketitle

 \section{Introduction}
    Quantum metrology aims to estimate physical parameters with the highest precision permitted by quantum mechanics. It is important both for establishing fundamental precision bounds and for enabling quantum-enhanced sensing in emerging quantum technologies. The achievable precision is characterized by the quantum Fisher information (QFI) through the quantum Cram\'er-Rao bound (QCRB) \cite{braunstein1994statistical,paris2009quantum,giovannetti2011advances,pezze2018quantum,liu2020quantum}. A central goal is therefore to identify mechanisms that improve the estimation precision from the standard quantum limit toward the Heisenberg limit, or even beyond it under appropriate resource constraints \cite{giovannetti2004quantum,escher2011general,brask2015improved}.
    
    Quantum criticality is characterized by the softening of excitation modes and the enhancement of quantum fluctuations \cite{hwang2015quantum,Li2026Criticality,Wang2026Dissipative}. Near a quantum phase transition (QPT), these critical properties can give rise to a divergent QFI, providing a route to quantum-enhanced metrology \cite{garbe2020critical,rams2018limits,sarkar2025exponentially,frerot2018quantum,chu2021dynamic,di2023critical} beyond conventional schemes based on entanglement \cite{pezze2009entanglement} or squeezing \cite{davis2016approaching}. However, a divergent QFI alone does not guarantee a practical metrological advantage, since critical slowing down and dissipation can alter the scaling once the relevant resources are taken into account \cite{garbe2020critical,alushi2024optimality}.
    
    Light-matter systems provide a versatile platform for investigating critical quantum metrology. Previous studies have explored critical metrological enhancement in the quantum Rabi model and its extensions \cite{garbe2020critical,xue2026quantum,ying2024quantum,cheng2025super,wang2025vacuum,ying2025upgrading}, as well as in the Dicke model \cite{wang2014quantum,bina2016dicke} and its anisotropic variant \cite{zhu2024quantum}. These studies motivate investigating how coupling local Rabi units into a photonic lattice reshapes metrological scaling.
    
    Collective effects in lattice and many-body systems can substantially enhance quantum metrology, with super-Heisenberg or even exponential QFI scaling emerging under suitable conditions \cite{rams2018limits,alushi2025collective,sarkar2025exponentially}. However, the resulting metrological advantage depends on the parameter being estimated, its coupling to collective modes, and the resources required to prepare and probe the system near criticality \cite{rams2018limits,hotter2024combining}. Lattice light-matter systems thus provide a natural setting for investigating how lattice collectivity reshapes parameter-dependent metrological scaling under resource constraints and dissipation.
    
    The Rabi-Hubbard model (RHM), in which local quantum Rabi units are embedded in an extended photonic lattice, provides a minimal framework for studying collective light-matter criticality. Photon hopping couples these local Rabi units and modifies the low-energy excitation spectrum near the superradiant transition \cite{schiro2013quantum,flottat2016quantum,schiro2016exotic}, making the RHM a natural platform for the parameter-dependent scaling discussed above. Related lattice  light-matter systems exhibit rich critical behavior, including geometrically frustrated superradiant transitions with unconventional critical scaling \cite{zhang2021quantum,fallas2022understanding,liang2026frustrated,li2025meissner,zhao2022frustrated,qin2024quantum}. The RHM has been realized in trapped-ion platforms \cite{mei2022experimental}, while related lattice  light-matter systems have been explored in circuit quantum electrodynamics (QED) \cite{fitzpatrick2017observation} and exciton-polariton lattices \cite{lackner2021tunable,jayaprakash2020two}.
    
    A central question is how photon hopping and the resulting collective low-energy modes modify the metrological properties of local Rabi units. In particular, it remains to be established how lattice collectivity alters the critical scaling of photon density and QFI, how the resulting metrological scaling depends on the estimated parameter, and how the associated metrological advantage is affected by finite frequency ratios and photon loss. The RHM provides a tractable framework for addressing these questions within a unified theoretical description.
    
    The remainder of this paper is organized as follows. Section~\ref{sec:model} introduces the RHM and analyzes the critical behavior of the excitation spectrum and photon number. In Sec.~\ref{sec:QFI_ground}, we derive the ground-state QFI for estimating $\omega$ and $\Delta$ and characterize its scaling under metrological resource constraints. Section~\ref{sec:dissipation} examines the effects of photon dissipation on the steady-state QFI and its resource scaling. We investigate finite-frequency effects on ground-state metrological scaling in Sec.~\ref{sec:finite_frequency}. Finally, Sec.~\ref{sec:conclusion} summarizes the main findings and discusses their implications for critical quantum sensing.
    
    \section{Superradiant phase transition and critical behavior}
    \label{sec:model}

    \subsection{Model and superradiant phase transition}
    \begin{figure}
		\centering
        \includegraphics[width=1\columnwidth]{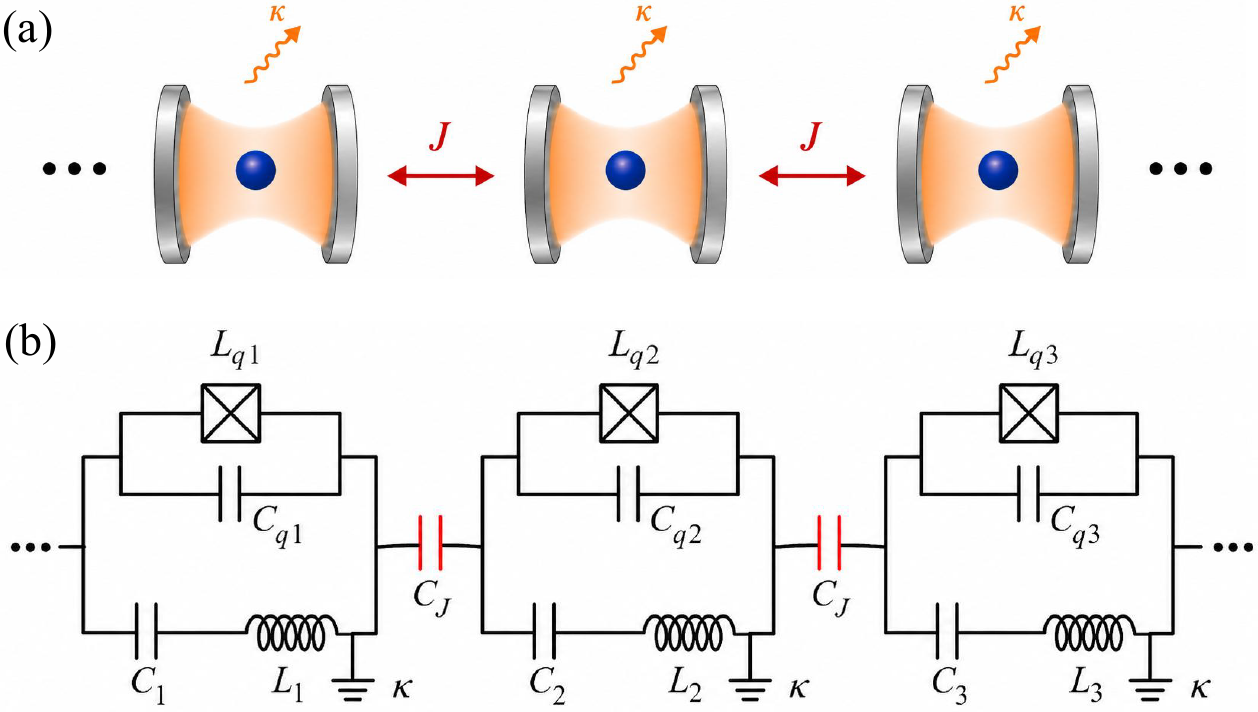}
        \caption{(a) Schematic diagram of the RHM. Each lattice site consists of a local Rabi model, and neighboring sites are coupled through photon hopping with strength $J$. Photon loss from each cavity is described by the dissipation rate $\kappa$.
        (b) Schematic circuit  QED architecture for realizing the RHM. Each cell realizes a local Rabi model through the coupling between an LC resonator $(L_i,C_i)$, which represents the cavity mode, and a Josephson-junction-based artificial atom described by an effective circuit $(L_{qi},C_{qi})$. The capacitive coupling $C_J$ between neighboring resonators gives rise to the effective photon hopping amplitude $J$, while photon loss from each resonator is characterized by the dissipation rate $\kappa$.}
		\label{fig:model}
	\end{figure}
    
    We consider a one-dimensional lattice of $N$ cavities with
    periodic boundary conditions, where each cavity hosts a
    single two-level atom, as illustrated in Fig.~\ref{fig:model}(a).
    The system is described by the RHM Hamiltonian
    \begin{equation}
        \begin{aligned}
            H &= \sum_{n=1}^{N}
            \left[
                \omega a_n^\dagger a_n
                + g(a_n^\dagger+a_n)\sigma_n^x
                + \frac{\Delta}{2}\sigma_n^z
            \right] \\
            &\quad
            + J\sum_{\langle n,m\rangle}
            (a_n^\dagger a_m+a_m^\dagger a_n),
            \label{eq:hamil_origin}
        \end{aligned}
    \end{equation}
    where $\omega$, $\Delta$, $g$, and $J$ denote the cavity
    frequency, atomic level splitting, local light-matter
    coupling strength, and nearest-neighbor photon-hopping
    amplitude, respectively. At each site $n$, $a_n$ and
    $a_n^\dagger$ are the photon annihilation and creation
    operators, respectively, while $\sigma_n^\alpha$
    ($\alpha=x,y,z$) represents the $\alpha$ component of the
    Pauli operator for the local two-level atom.
    For a uniform lattice with periodic boundary conditions,
    the Hamiltonian in Eq.~\eqref{eq:hamil_origin} is invariant
    under discrete lattice translations. It also possesses a
    global $\mathbb{Z}_2$ parity symmetry generated by
    $\hat{P}=\prod_{n=1}^{N}
    \left(-\sigma_n^z e^{i\pi a_n^\dagger a_n}\right)$.
    
    A possible circuit  QED realization of the RHM is illustrated in Fig.~\ref{fig:model}(b). Each unit cell consists of an LC resonator $(L_i,C_i)$ coupled to a Josephson-junction-based artificial atom characterized by the effective circuit
    parameters $(L_{qi},C_{qi})$. Capacitive coupling $C_J$ between neighboring resonators induces an effective photon hopping amplitude $J$, while photon loss from each resonator is characterized by the dissipation rate $\kappa$ \cite{gely2017convergence,forn2019ultrastrong}. As a representative parameter choice, $C_i=100\,\mathrm{fF}$ and
    $L_i=253\,\mathrm{nH}$ yield a resonator frequency
    $\omega/2\pi\simeq1\,\mathrm{GHz}$. Choosing $C_{qi}=50\,\mathrm{fF}$ and $L_{qi}=1.27\,\mathrm{nH}$
    gives an effective atomic splitting
    $\Delta/2\pi\simeq20\,\mathrm{GHz}$. A coupling capacitance of approximately $C_J=10\,\mathrm{fF}$ corresponds to an effective hopping amplitude $|J|/2\pi\simeq50\,\mathrm{MHz}$,
    consistent with $J=-0.05\omega$ in the numerical calculations. For the dissipative regime, we use $\kappa/2\pi=100\,\mathrm{MHz}$, corresponding to $\kappa=0.1\omega$.

    \begin{figure}
		\centering
        \includegraphics[width=1\columnwidth]{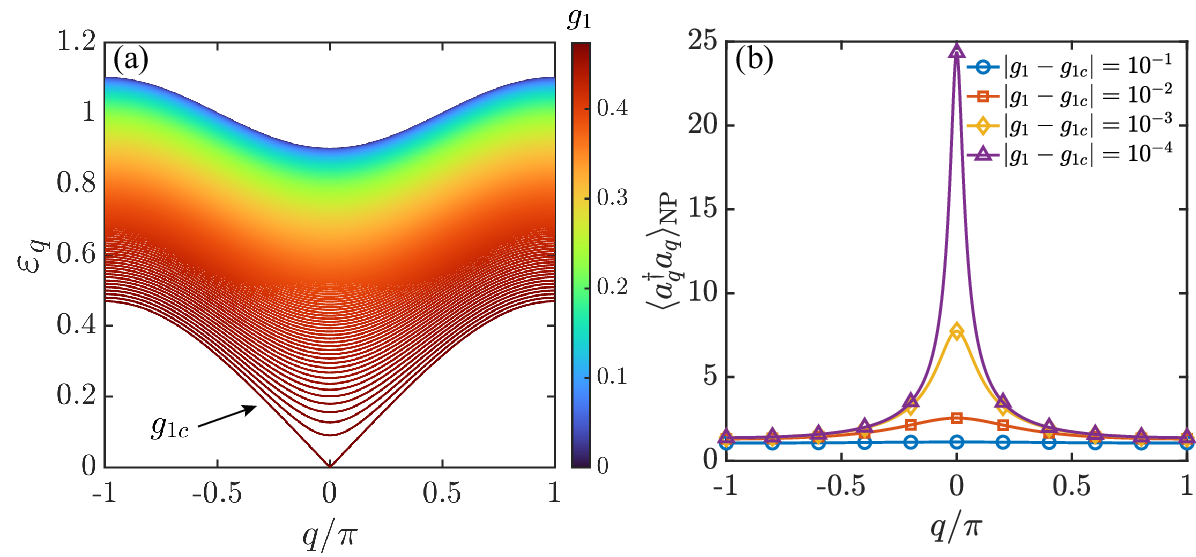}
		\caption{(a) Excitation energy spectrum of the RHM for different $g_1$ $\left(g_1 \le g_{1c}\right)$ in momentum space. (b) Momentum space distribution of local average photon number for different $|g_{1c}-g_1|$. Coupling is fixed at $J=-0.05\omega$.}
		\label{fig:spectrum+nk}
	\end{figure}
    
    In the weak-coupling regime, the system is in the normal phase (NP), characterized by the atomic subsystem being polarized in the spin-down state $\ket{\dots\downarrow \downarrow\downarrow\dots}$ and a nearly vanishing mean photon number. In the large atomic-splitting limit ($\eta=\Delta/\omega\to \infty$) and small $|J|$, a Schrieffer-Wolff (SW) transformation can be applied to the Hamiltonian~\eqref{eq:hamil_origin} with the unitary operator $U=\exp[-ig_1 \sqrt{\omega/\Delta}\sum_n\sigma_n^y (a_n^\dagger+a_n)]$, where $g_1=g/\sqrt{\omega\Delta}$ is the rescaled coupling strength. Expanding the transformed Hamiltonian to second order in $\mathcal{O}(\Delta^{-1})$ and projecting onto the $\ket{\dots\downarrow \downarrow\downarrow\dots}$ subspace yields the effective quadratic bosonic Hamiltonian
	\begin{equation}
		\begin{aligned}
			H_{\mathrm{NP}}^{\downarrow}
			&= \sum_{n=1}^{N} \left[ (\omega-2\omega g_1^2)a_n^\dagger a_n
			-\omega g_1^2(a_n^2+a_n^{\dagger2}) \right]\\
			&+J\sum_{\langle n,m\rangle}(a_n^\dagger a_m+a_m^\dagger a_n)+E_0,
			\label{eq:NP_hamiltonian}
		\end{aligned}
	\end{equation}
	where the constant energy is
	$E_0 = N[-\Delta/2-\omega g_1^2]$. Exploiting translational invariance, we introduce the Fourier transform
    $a_n=\frac{1}{\sqrt N}\sum_q e^{-iqn}a_q$, where $q=2\pi m/N \in (-\pi,\pi]$ with $m= -N/2+1,\dots, N/2$ for even $N$. In momentum space, the Hamiltonian takes the form 
    \begin{equation}
	   \begin{aligned}
		H_{\mathrm{NP}}^{\downarrow} 
		&=\sum_q\left[\omega_q a_q^\dagger a_q
		-\omega g_1^2(a_q a_{-q}+a_q^\dagger a_{-q}^\dagger)\right]+E_0,
		\label{eq:NP_momentum}
	   \end{aligned}
    \end{equation}
    with $\omega_q=\omega-2\omega g_1^2+2J\cos q$. The effective Hamiltonian~\eqref{eq:NP_momentum} can then be diagonalized by a squeezing transformation $S = \prod_q \exp [\frac{\lambda_q}{2}(a_q^\dagger a_{-q}^\dagger - a_q a_{-q})]$ with the squeezing parameter
    $\lambda_q=\frac14\ln[(\omega_q+2\omega g_1^2)/(\omega_q-2\omega g_1^2)]$. The resulting diagonal Hamiltonian reads
    $H_{\mathrm{NP}}^{\downarrow}=\sum_q \varepsilon_q \tilde a_q^\dagger \tilde a_q+E_g$,
    with the excitation spectrum $\varepsilon_q=\sqrt{\omega_q^2-4\omega^2 g_1^4}$ [see Appendix~\ref{appendix A} for more details].
    
    The mean photon number of momentum mode $q$ in the NP
    is given by $\langle a_q^\dagger a_q\rangle_{\mathrm{NP}}=\sinh^2\lambda_q=\frac{1}{2}(\omega_q/\varepsilon_q-1)$. By translational invariance, the mean photon number is identical at every site and is given by $\langle a_n^\dagger a_n\rangle_{\mathrm{NP}}=\frac{1}{2N}\sum_q(\omega_q/\varepsilon_q-1)$. As $g_1$ approaches its critical value, the excitation gap closes, signaling the onset of the superradiant phase transition (SRT). The gap-closing condition $\varepsilon_q=0$ yields the momentum-dependent critical coupling
    \begin{equation}
        g_{1c}(q)
        =\frac{1}{2}\sqrt{\frac{\omega+2J\cos q}{\omega}}.
        \label{eq:critical_q}
    \end{equation}
    For ferromagnetic coupling ($J<0$), the RHM is free of
    geometric frustration for both even and odd lattice sizes
    \cite{zhao2022frustrated,zhang2021quantum}.
    Consequently, the critical mode is located at the center
    of the Brillouin zone, $q=0$, yielding the critical
    coupling $g_{1c}=\frac{1}{2}\sqrt{1+2J/\omega}$.
    In the decoupled limit $J\to0$, this expression reduces
    to $g_{1c}=1/2$, recovering the critical coupling of
    the isolated QRM in the large atomic-splitting limit
    \cite{hwang2015quantum}.
    
    As shown in Fig.~\ref{fig:spectrum+nk}(a), the lowest
    excitation mode is located at $q=0$. As $g_1$ approaches
    the critical coupling $g_{1c}$ from below, this mode
    softens and its excitation gap closes, signaling the onset
    of a continuous QPT. Correspondingly, Fig.~\ref{fig:spectrum+nk}(b) shows that
    the momentum-space photon number distribution becomes
    increasingly peaked around $q=0$, reflecting the enhancement
    of critical quantum fluctuations. For $g_1>g_{1c}$,
    the system enters the superradiant phase, characterized
    by macroscopic photon occupation and spontaneous breaking
    of the global $\mathbb{Z}_2$ parity symmetry in the
    large-atomic-splitting limit
    [see Appendix~\ref{appendix A} for details].
	
    \subsection{Critical behavior in finite lattices and the thermodynamic limit}
	
	\begin{figure}
		\centering
        \includegraphics[width=1\columnwidth]{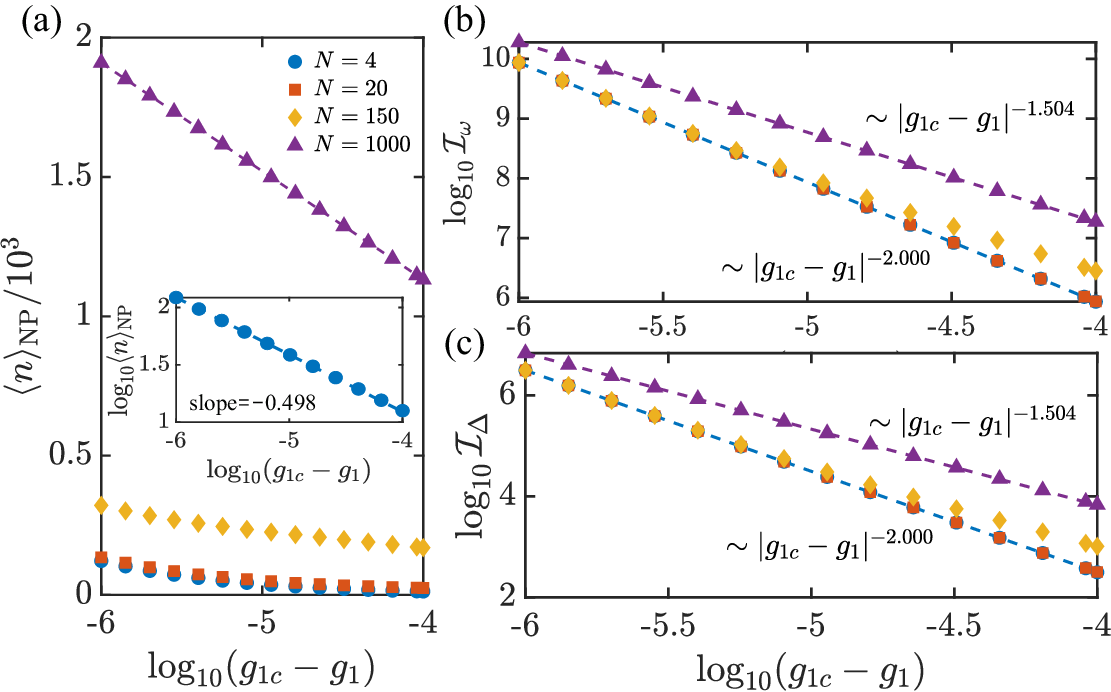}
        \caption{(a) Total photon number for different lattice sizes $N$ as a function of $g_{1c}-g_1$, plotted on a semilogarithmic scale. The inset of panel (a) corresponds to the case $N=4$ on a log-log scale. Scaling of the QFI as a function of $|g_1-g_{1c}|$ for different $N$, with respect to the estimated parameters $\omega$  (b) and $\Delta$ (c). Different colors and symbols denote the numerical results for different $N$, while the dashed lines represent the corresponding fits. Other parameter is fixed at $J=-0.05\omega$.}
	\label{fig:n+QFI}
	\end{figure}
	
    For finite $N$, the allowed momenta remain discrete,
    with the critical mode $q_c=0$ always included. As $g_1$ approaches $g_{1c}$ from below, the excitation gap of the $q=0$ mode closes, while all other momentum modes remain gapped. The total mean photon number in the NP is given by
    $\langle a^\dagger a\rangle_{\mathrm{NP}}
    =\sum_q(\omega_q/\varepsilon_q-1)/2$.
    Separating the contribution of the critical mode, we obtain
    \begin{equation}
        \begin{aligned}
            \langle a^\dagger a\rangle_{\mathrm{NP}}
            &=\frac{1}{2}
            \left(\frac{\omega_0}{\varepsilon_0}-1\right)
            +\frac{1}{2}\sum_{q\neq0}
            \left(\frac{\omega_q}{\varepsilon_q}-1\right)\\
            &\sim |g_{1c}-g_1|^{-1/2}.
        \end{aligned}
        \label{eq:finite_photon_scaling}
    \end{equation}
    Near the critical point, the divergence of the total photon number is dominated by the soft mode at $q=0$, yielding a critical exponent of $-1/2$. As shown in the inset of Fig.~\ref{fig:n+QFI}(a), the numerical results for $N=4$ agree well with this analytical prediction.

    In the thermodynamic limit $N\to\infty$, the momentum
    spectrum becomes continuous, and the discrete sum is
    replaced by the integral
    $(1/N)\sum_q\to(1/2\pi)\int_{-\pi}^{\pi}dq$.
    To determine the leading critical behavior, we define
    $\delta=g_{1c}-g_1>0$ and expand the excitation spectrum
    around the critical momentum $q_c=0$. Using
    $\cos q\simeq1-q^2/2$ and retaining the leading terms
    in $\delta$ and $q^2$, we obtain
    $\varepsilon_q^2\simeq
    32\omega^2g_{1c}^3\delta-4\omega g_{1c}^2Jq^2$
    and $\omega_q\simeq2\omega g_{1c}^2$.
    Consequently, the leading singular contribution to the
    total photon number is
    \begin{equation}
        \begin{aligned}
            \braket{a^\dagger a}_{\mathrm{NP}}
            &\simeq
            \frac{N\omega g_{1c}^2}{2\pi}
            \int_{-\pi}^{\pi}
            \frac{dq}{
            \sqrt{32\omega^2g_{1c}^3\delta
            +4\omega g_{1c}^2|J|q^2}}\\
            &=
            \frac{Ng_{1c}}{2\pi}
            \sqrt{\frac{\omega}{|J|}}
            \operatorname{arsinh}
            \left(
            \pi\sqrt{\frac{|J|}{8\omega g_{1c}\delta}}
            \right)\\
            &\sim
            -\frac{Ng_{1c}}{4\pi}
            \sqrt{\frac{\omega}{|J|}}
            \ln|g_{1c}-g_1|.
            \label{eq:log_divergence}
        \end{aligned}
    \end{equation}
    As shown in the main panel of Fig.~\ref{fig:n+QFI}(a),
    the numerical results agree with the predicted logarithmic
    divergence. In contrast to the finite-size case, the
    singularity arises from the collective contribution of a
    continuum of low-energy modes near the critical momentum,
    rather than from a single isolated soft mode.

    The crossover between the finite-size and thermodynamic limit regimes can be understood from the low-energy expansion $\varepsilon_q^2\simeq 32\omega^2g_{1c}^3\delta-4\omega g_{1c}^2Jq^2$, where $\delta=g_{1c}-g_1>0$. For a finite lattice, the smallest nonzero momentum is $\Delta q=2\pi/N$. Comparing the two terms in the excitation spectrum, we identify a characteristic crossover scale $\delta_N=\pi^2|J|/(2\omega g_{1c}N^2)$. For $\delta\ll\delta_N$, the critical divergence is dominated by the isolated $q=0$ mode, yielding the power-law scaling $\langle a^\dagger a\rangle_{\mathrm{NP}} \sim\delta^{-1/2}$. In contrast, for $\delta\gg\delta_N$ within the critical regime, many low-energy modes contribute, and the discrete momentum sum approaches a continuum integral, leading to the logarithmic scaling in Eq.~\eqref{eq:log_divergence}.The scaling $\delta_N\propto N^{-2}$ indicates that the critical region dominated by the discrete soft mode shrinks with increasing lattice size and vanishes in the thermodynamic limit.

    These features of the excitation spectrum and photon-number divergence directly control the metrological sensitivity near criticality. To quantify this, we now turn to the QFI, which provides the ultimate precision bound for estimating $\omega$ and $\Delta$ under given resources.
    
	\section{Ground-State QFI}
	\label{sec:QFI_ground}

    For a parameter-dependent state $\rho_\theta$, the QCRB gives
    $\mathrm{Var}(\hat{\theta})\geq1/(\nu\mathcal{I}_\theta)$
    for an unbiased estimator \cite{braunstein1994statistical,giovannetti2011advances},
    where $\nu$ is the number of independent measurements
    and $\mathcal{I}_\theta$ is the QFI for $\theta$
    \cite{paris2009quantum,pezze2018quantum,liu2020quantum}.
    For a given metrological resource $\mathcal{R}$,
    the standard quantum limit  (SQL) and Heisenberg scaling (HS) correspond to $\mathcal{I}_\theta\sim\mathcal{R}$
    and $\mathcal{I}_\theta\sim\mathcal{R}^2$, respectively
    \cite{giovannetti2004quantum,escher2011general,
    brask2015improved,daryanoosh2018experimental}.
    Faster scaling, including
    $\mathcal{I}_\theta\sim\mathcal{R}^\alpha$ with
    $\alpha>2$ and exponential scaling, is termed
    super-HS
    \cite{cheng2025super,hou2021super,rams2018limits},
    while $1<\alpha<2$ is called sub-HS.
    
    Near the critical point, enhanced quantum fluctuations
    give rise to strong parameter sensitivity. To exploit
    this critical enhancement, we consider the ground state
    of the RHM in the NP, which, in the large-atomic-splitting
    limit, takes the form
    \begin{equation}
    	\ket{G} = \prod_{q} \mathrm{exp} \left[\frac{\lambda_q}{2}\left(a_q^\dagger a_{-q}^\dagger - a_q a_{-q}\right)\right]\ket{0}_q \otimes \ket{\downarrow}_q. 
    \end{equation}
    where $\ket{0}_{\mathrm{ph}}$ denotes the photonic vacuum.
    For a pure state, the QFI with respect to the estimated
    parameter $\theta$ is given by
    \begin{equation}
        \mathcal{I}_{\theta}
        =4\left[
            \langle\partial_{\theta}G|\partial_{\theta}G\rangle
            -|\langle G|\partial_{\theta}G\rangle|^2
        \right].
    \end{equation}
    We take  the cavity frequency $\omega$ and the
    atomic level splitting $\Delta$ as the parameters to be estimated. Keeping the remaining Hamiltonian parameters
    fixed, the corresponding QFIs are
    \begin{equation}
        \begin{aligned}
            \mathcal{I}_{\omega}
            &=2\sum_q\frac{\omega^2g_1^4}{\varepsilon_q^4},\\
            \mathcal{I}_{\Delta}
            &=2\sum_q
            \frac{\omega^2g_1^4(\omega+2J\cos q)^2}
            {\Delta^2\varepsilon_q^4}.
        \end{aligned}
    \end{equation}
    As $g_1$ approaches $g_{1c}$ from below, the leading
    critical behaviors for finite $N$ and in the
    thermodynamic limit are, respectively,
    \begin{equation}
        \begin{aligned}
            \mathcal{I}_{\omega,\Delta}
            &\sim |g_{1c}-g_1|^{-2},\\
            \mathcal{I}_{\omega,\Delta}^{\infty}
            &\sim N|g_{1c}-g_1|^{-3/2}.
        \end{aligned}
        \label{eq:QFI_g}
    \end{equation}
    
    \begin{figure}
		\centering
		\includegraphics[width=1\columnwidth]{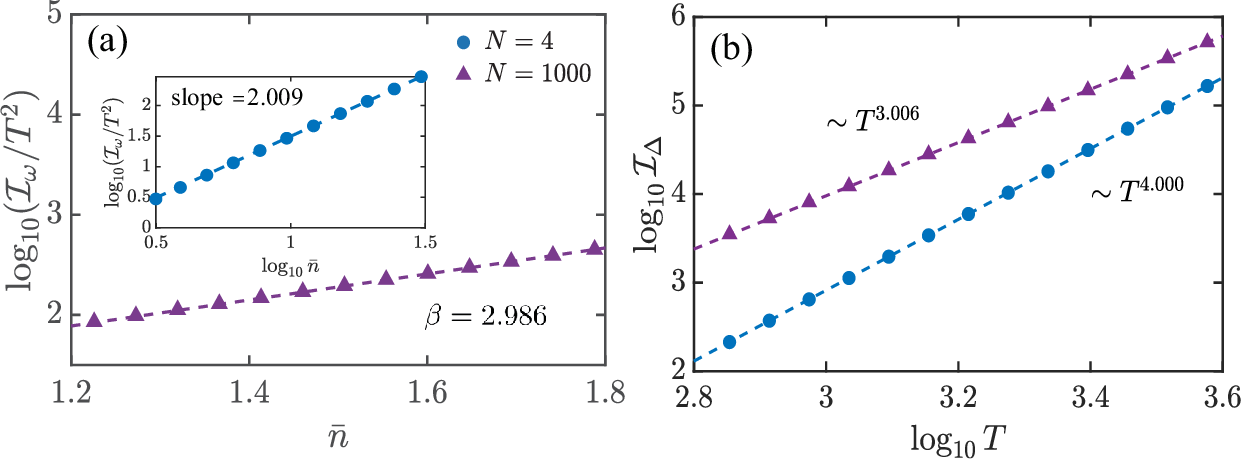}
         \caption{(a) Ground-state QFI normalized by the time resource, $\mathcal{I}_\omega/T^2$, as a function of the photon number density $\bar{n}$. The main panel is shown on a semilogarithmic scale, while the inset is shown on a log-log scale. (b) Ground-state QFI $\mathcal{I}_\Delta$ as a function of the protocol duration $T$ on a log-log scale. Blue circles and purple triangles denote the numerical results for $N=4$ and $N=1000$, respectively, and the dashed lines show the corresponding fits. Other parameters are fixed at $J=-0.05\omega$ and $\gamma=0.1$.}
        \label{fig:QFI_scaling}
	\end{figure}
    
    Figure~\ref{fig:n+QFI}(b) and (c) illustrate the critical scaling of the QFIs for estimating $\omega$ and $\Delta$, respectively. For finite $N$, both QFIs exhibit a critical divergence with an exponent of $-2$ as $g_1\to g_{1c}$. In the thermodynamic limit, the critical exponent changes to $-3/2$, consistent with the analytical prediction in Eq.~\eqref{eq:QFI_g}.
    
    To assess the metrological performance of the RHM, we
    compare its QFI scaling with that of standard quantum
    metrological protocols. For cavity-frequency $\omega$ estimation,
    lossless interferometry provides a benchmark with HS $\mathcal{I}_\omega\sim n^2T^2$ \cite{barbieri2022optical,giovannetti2011advances},
    where $n$ is the mean photon number and $T$ is the
    protocol duration. For the lattice system, we characterize
    the local photonic resource by the photon-number density
    $\bar n=\braket{a^\dagger a}_{\mathrm{NP}}/N$, while
    accounting separately for the lattice size $N$ and
    duration $T$. For estimating the atomic level splitting
    $\Delta$, ideal Ramsey interferometry provides a
    benchmark with $\mathcal{I}_\Delta\sim T^2$ per probe \cite{pezze2018quantum}. Accordingly, we use the protocol duration $T$ as the relevant time resource for $\Delta$ estimation.

    The protocol duration $T$ is dominated by the adiabatic
    ground-state preparation time. Owing to critical slowing
    down, the closing excitation gap leads to
    $T\sim(\gamma\varepsilon_0)^{-1}
    \sim\gamma^{-1}|g_{1c}-g_1|^{-1/2}$,
    where $\gamma\ll1$ controls the excitation probability
    and ensures approximately adiabatic evolution
    [see Appendix~\ref{appendix B}].
    The resulting resource-dependent QFI scalings for
    finite $N$ and in the thermodynamic limit are
    \begin{equation}
        \begin{aligned}
            \mathcal{I}_\omega
            &\sim \gamma^2N^2\bar n^2T^2,
            &\mathcal{I}_\Delta
            &\sim \gamma^4T^4,\\
            \mathcal{I}_\omega^\infty
            &\sim \gamma^2NT^2e^{\beta\bar n},
            &\mathcal{I}_\Delta^\infty
            &\sim \gamma^3NT^3,
        \end{aligned}
        \label{eq:QFI_scaling}
    \end{equation}
    where $\beta=2\pi\sqrt{|J|/\omega}/g_{1c}$.
    For comparison, $N$ independent critical Rabi probes
    with the same local photon number $\bar n$ and protocol
    duration $T$ yield
    $\mathcal{I}_\omega^{\mathrm{ind}}
    \sim\gamma^2N\bar n^2T^2$ and
    $\mathcal{I}_\Delta^{\mathrm{ind}}
    \sim\gamma^4NT^4$
    \cite{garbe2020critical}.

    \begin{figure}
        \centering
        \includegraphics[width=\columnwidth]{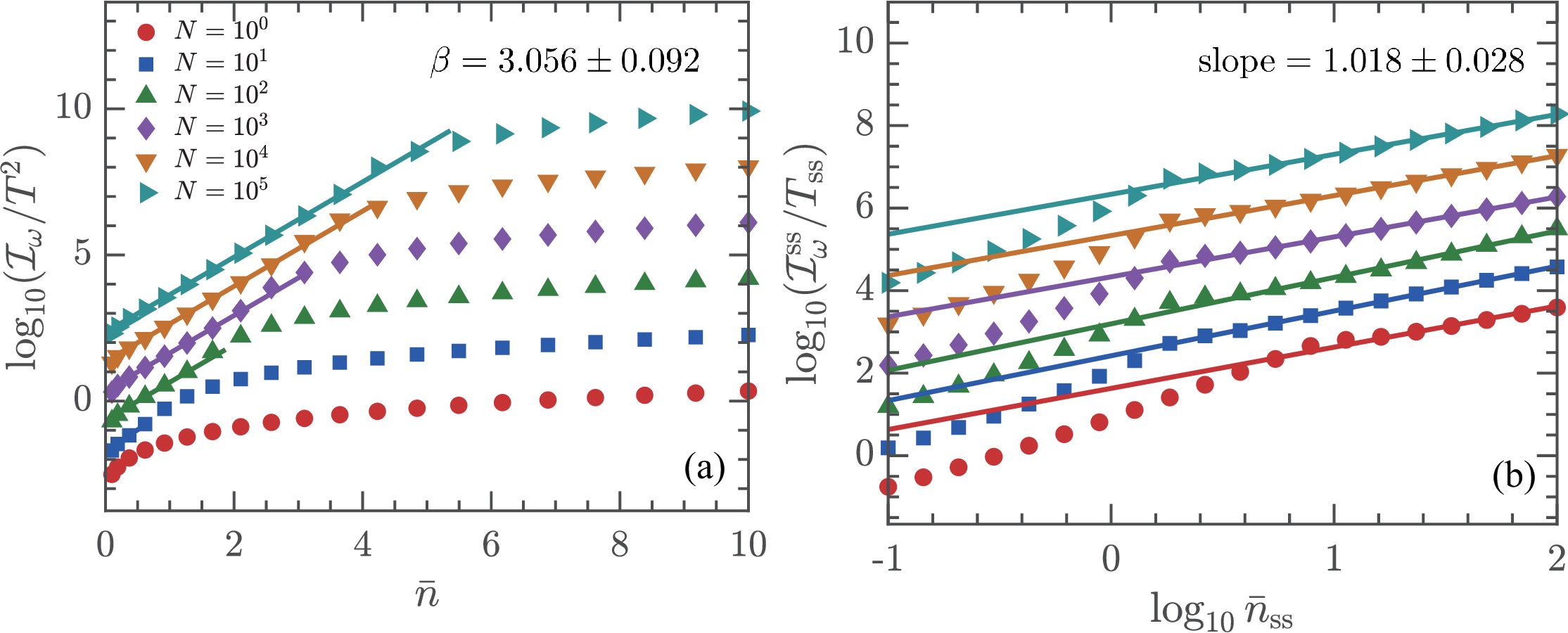}
        \caption{
        Scaling of the ground-state QFI $\mathcal{I}_{\omega}/T^2$
        (a) and steady-state QFI
        $\mathcal{I}_{\omega}^{\mathrm{ss}}/T_{\mathrm{ss}}$
        (b) with photon-number densities $\bar{n}$ and
        $\bar{n}_{\mathrm{ss}}$, respectively, for different
        lattice sizes $N$.
        Other parameters are fixed at $J=-0.05\omega$,
        $\gamma=0.1$, and $\kappa=0.1\omega$.
        }
        \label{fig:crossover}
    \end{figure}
    
    For $\omega$ estimation, the finite RHM retains quadratic HS with respect to the photon-number density and protocol duration, with an additional $N$-fold enhancement over independent critical Rabi probes. In the thermodynamic limit, the dependence on the photon-number density becomes exponential, yielding super-HS, as shown in Fig.~\ref{fig:QFI_scaling}(a). The numerically fitted exponent $\beta=2.986$ agrees well with the analytical prediction $2.962$ for $J/\omega=-0.05$. This exponential enhancement arises from the collective contribution of a continuum of low-energy modes and is absent in the independent-probe benchmark.

    In contrast, for $\Delta$ estimation, the finite RHM retains quartic super-HS with respect to the time resource but lacks the extensive enhancement proportional to $N$. In the thermodynamic limit, the time-resource exponent decreases from $4$ to $3$, while remaining super-HS relative to ideal Ramsey interferometry, as shown in Fig.~\ref{fig:QFI_scaling}(b). These contrasting behaviors arise from the distinct roles of the estimated parameters in the critical mode structure. The cavity frequency $\omega$ directly affects the photonic dispersion and squeezing of low-energy modes, whereas the atomic splitting $\Delta$ enters primarily through the effective  light-matter coupling. Consequently, lattice collectivity enhances the photon-resource scaling for $\omega$ estimation while weakening the time-resource scaling for $\Delta$ estimation.

    The competition between the distance to criticality
    $\delta=|g_1-g_{1c}|$ and the finite-size scale
    $\delta_N\propto N^{-2}$ determines the crossover
    of the photon-resource scaling. Combining this relation with the logarithmic divergence $\bar{n}\sim-(2\beta)^{-1}\ln\delta$, we obtain the characteristic photon-number density
    \begin{equation}
        \bar{n}_c(N) \sim \frac{\ln N}{\beta},
    \end{equation}
    where $\beta=(2\pi/g_{1c})\sqrt{|J|/\omega}$.
    For $\delta\gg\delta_N$, the continuum of low-energy modes gives rise to exponential photon-resource scaling, whereas for $\delta\ll\delta_N$, the isolated critical mode dominates, yielding quadratic scaling. As shown in Fig.~\ref{fig:crossover}(a), increasing the lattice size shifts the crossover toward higher photon-number densities, extending the exponential scaling regime. Only in the thermodynamic limit $N\to\infty$ does $\bar{n}_c(N)$ diverge, allowing the exponential enhancement to persist arbitrarily close to the critical point.

	\section{Effects of dissipation}
    \label{sec:dissipation}
    The scaling results above were obtained for the ground state in the absence of dissipation.  In realistic light-matter systems, however, photon loss can significantly modify critical fluctuations and thus the metrological precision. To assess its impact, we consider photon dissipation in the NP, described by the Lindblad master equation
    \begin{equation}
        \dot{\rho}
        =-i[H_{\mathrm{NP}}^{\downarrow},\rho]
        +\kappa\sum_n\mathcal{D}[a_n]\rho,
    \end{equation}
    where $\mathcal{D}[a_n]\rho =2a_n\rho a_n^\dagger -a_n^\dagger a_n\rho -\rho a_n^\dagger a_n$ denotes the Lindblad dissipator with loss coefficient $\kappa$. In momentum space, the effective Hamiltonian couples the modes $q$ and $-q$. The Hamiltonian then separates as $H_{\mathrm{NP}}^{\downarrow}=\sum_q H_q+E_0$, where $H_q=(A_q-2\omega g_1^2)a_q^\dagger a_q -\omega g_1^2(a_q^2+a_q^{\dagger 2})$ and $A_q=\omega+2J\cos q$. Since the photon-loss dissipator is invariant under this mode transformation, the dynamics separates into independent single-mode sectors. For an initially factorized state, the total density matrix takes the form $\rho_{\mathrm{tot}}=\bigotimes_q\rho_q$, where each $\rho_q$ obeys $\dot{\rho}_q=-i[H_q,\rho_q]+\kappa\mathcal{D}[a_q]\rho_q$.
    
    Introducing the quadratures $x_q=(a_q+a_q^\dagger)/\sqrt{2}$ and $p_q=i(a_q^\dagger-a_q)/\sqrt{2}$ in the momentum space, the master equation can be mapped onto a Fokker-Planck equation (FPE) for the Wigner function. For a zero-mean Gaussian state, the Wigner function reads $W_q(\mathbf{x}_q)=\exp[-\mathbf{x}_q^T\sigma_q^{-1}\mathbf{x}_q/2]/(2\pi\sqrt{\det\sigma_q})$, where $\mathbf{x}_q=(x_q,p_q)^T$ and $\sigma_q$ is the covariance matrix. The corresponding evolution equation is
    \begin{equation}
        \partial_t\sigma_q
        =B_q\sigma_q+\sigma_q B_q^T
        -2\kappa(\sigma_q-\sigma^L),
        \label{eq:covariance}
    \end{equation}
    with
    \begin{equation}
        B_q=
        \begin{pmatrix}
            0&A_q\\
            4\omega g_1^2-A_q&0
        \end{pmatrix},
    \end{equation}
    where $\sigma^L=I_2/2$ denotes the vacuum covariance matrix associated with photon loss. To solve Eq.~\eqref{eq:covariance}, we introduce the eigenmatrices $M_i$ satisfying $B_qM_i+M_iB_q^T=\lambda_iM_i$. Expanding the covariance matrix and the vacuum covariance matrix as $\sigma_q=\sum_i c_iM_i$ and $\sigma^L=\sum_i c_i^LM_i$, respectively, we obtain the evolution equation for the coefficients is given by $\partial_t c_i=-\tilde{\lambda}_i (c_i-2\kappa c_i^L/\tilde{\lambda}_i)$, where $\tilde{\lambda}_i=2\kappa-\lambda_i$. The corresponding solution reads $c_i(t)=[c_i(0)-2\kappa c_i^L/\tilde{\lambda}_i] e^{-\tilde{\lambda}_i t} +2\kappa c_i^L/\tilde{\lambda}_i$. Further details of the Fokker-Planck formulation and covariance-matrix solution are provided in Appendix~\ref{appendix C}.
    
    In the long-time limit $t\to\infty$, the system approaches a steady state characterized by the covariance matrix $\sigma_q^{\mathrm{ss}}=\sum_i c_i^{\mathrm{ss}}M_i$, which yields
    \begin{equation}
        \sigma_q^{\mathrm{ss}}
        =\frac{1}{2D_q}
        \begin{pmatrix}
            D_q+2\omega g_1^2A_q
            &2\kappa\omega g_1^2\\
            2\kappa\omega g_1^2
            &D_q+2\omega g_1^2(4\omega g_1^2-A_q)
        \end{pmatrix},
    \end{equation}
    where $D_q=\kappa^2-A_q(4\omega g_1^2-A_q)$. The dissipative critical point is determined by the instability of the lowest momentum mode $q=0$, for which $D_0=0$. The corresponding critical coupling is
    \begin{equation}
        g_{1c}^{\mathrm{ss}}
        =\frac{1}{2}
        \sqrt{
            \frac{(\omega+2J)^2+\kappa^2}
            {\omega(\omega+2J)}
        }.
    \end{equation}
    In the decoupled limit $J\to0$, this expression reduces to $g_{1c}^{\mathrm{ss}} =\sqrt{1+\kappa^2/\omega^2}/2$, in agreement with the mean-field result for the dissipative QRM~\cite{hwang2018dissipative}.
    
	\begin{figure}
		\centering
		\includegraphics[width=1\columnwidth]{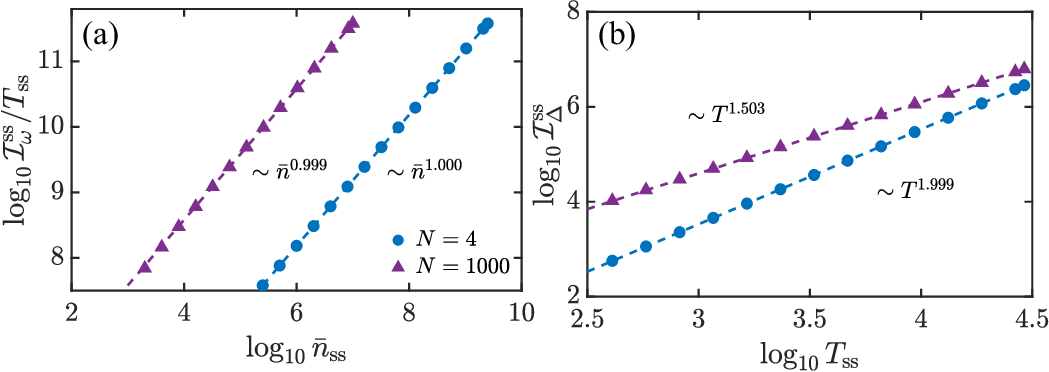}
        \caption{(a) Steady-state QFI normalized by the relaxation-time resource, $\mathcal{I}_\omega^{\rm ss}/T_{\rm ss}$, as a function of the steady-state photon number density $\bar{n}_{\rm ss}$. (b) Steady-state QFI $\mathcal{I}_\Delta^{\rm ss}$ as a function of the relaxation time $T_{\rm ss}$. Both panels are shown on log-log scales. Blue circles and purple triangles denote the numerical results for $N=4$ and $N=1000$, respectively, and the dashed lines show the corresponding fits. Other parameters are fixed at $\kappa=0.1\omega$ and $J=-0.05\omega$.}
		\label{fig:QFI_scaling_diss}
	\end{figure}

    As $g_1$ approaches the dissipative critical coupling $g_{1c}^{\mathrm{ss}}$ from below, the mean photon number of mode $q$ is given by $\braket{a^\dagger a}_q^{\mathrm{ss}} =(\mathrm{Tr}\sigma_q^{\mathrm{ss}}-1)/2 =2\omega^2g_1^4/D_q$. For finite $N$, the critical divergence is dominated by the soft mode at $q=0$, yielding $\braket{a^\dagger a}_{\mathrm{NP}}^{\mathrm{ss}} =\sum_q\braket{a^\dagger a}_q^{\mathrm{ss}} \sim|g_{1c}^{\mathrm{ss}}-g_1|^{-1}$. In the thermodynamic limit, the continuum of low-energy modes modifies the critical scaling, giving $\braket{a^\dagger a}_{\mathrm{NP}}^{\mathrm{ss}} \sim N|g_{1c}^{\mathrm{ss}}-g_1|^{-1/2}$.

    Finally, we estimate the time required to reach the steady state. Near the dissipative critical point, the relaxation dynamics is governed by the slowest decay rate $\tilde{\lambda}_{+,0}=2\kappa-\lambda_{+,0}$, yielding $T_{\mathrm{ss}}\sim\tilde{\lambda}_{+,0}^{-1}\sim|g_{1c}^{\mathrm{ss}}-g_1|^{-1}$. Since the steady state is Gaussian with vanishing first moments, the QFI for each independent mode can be obtained from its covariance matrix \cite{garbe2020critical},
    \begin{equation}
        \mathcal{I}_{\theta,q}^{\mathrm{ss}}=\frac{8d_q^4\mathrm{Tr}[(\sigma_q^{-1}\partial_\theta\sigma_q)^2]-2\mathrm{Tr}[(\partial_\theta\sigma_q K)^2]}{16d_q^4-1},
    \end{equation}
    where $\sigma_q\equiv\sigma_q^{\mathrm{ss}}$, $d_q=\sqrt{\det\sigma_q}$, $\partial_\theta$ denotes differentiation with respect to the estimated parameter $\theta$, and $K$ is the symplectic matrix. The total QFI is additive, $\mathcal{I}_\theta^{\mathrm{ss}}=\sum_q\mathcal{I}_{\theta,q}^{\mathrm{ss}}$. As $g_1$ approaches $g_{1c}^{\mathrm{ss}}$, critical steady-state fluctuations lead to divergent QFIs, with $\mathcal{I}_{\omega,\Delta}^{\mathrm{ss}}\sim|g_{1c}^{\mathrm{ss}}-g_1|^{-2}$ for finite $N$ and $\mathcal{I}_{\omega,\Delta}^{\mathrm{ss},\infty}\sim N|g_{1c}^{\mathrm{ss}}-g_1|^{-3/2}$ in the thermodynamic limit. Expressing these critical divergences in terms of the relaxation time $T_{\mathrm{ss}}$ and steady-state photon-number density $\bar n_{\mathrm{ss}}$, we obtain the resource-dependent QFI scalings
    \begin{equation}
        \begin{aligned}
            \mathcal{I}_\omega^{\mathrm{ss}} &\sim N\bar n_{\mathrm{ss}}T_{\mathrm{ss}}, \quad
            &\mathcal{I}_\Delta^{\mathrm{ss}} &\sim T_{\mathrm{ss}}^2,\\
            \mathcal{I}_\omega^{\mathrm{ss},\infty} &\sim N\bar n_{\mathrm{ss}}T_{\mathrm{ss}}, \quad
            &\mathcal{I}_\Delta^{\mathrm{ss},\infty} &\sim NT_{\mathrm{ss}}^{3/2}.
        \end{aligned}
        \label{eq:QFI_scaling_diss}
    \end{equation}

    As shown in Fig.~\ref{fig:QFI_scaling_diss}(a), the steady-state QFI $\mathcal{I}_\omega^{\mathrm{ss}}$ exhibits linear scaling with the photon-number resource at fixed $T_{\mathrm{ss}}$ for both finite $N$ and in the thermodynamic limit, corresponding to SQL. Photon dissipation thus eliminates the exponential photon-resource enhancement found in the ground-state protocol. For atomic-splitting estimation $\Delta$, Fig.~\ref{fig:QFI_scaling_diss}(b) shows that the time-resource exponent decreases from $2$ at finite $N$ to $3/2$ in the thermodynamic limit, corresponding to HS and sub-HS, respectively. These numerical results agree with the analytical predictions in Eq.~\eqref{eq:QFI_scaling_diss}, demonstrating that dissipation suppresses the metrological enhancement while preserving the parameter-dependent effects of lattice collectivity.
    
    The disappearance of exponential enhancement can be
    attributed to the different critical scaling of
    photon-number fluctuations. In the ground-state protocol, the continuum of squeezed low-energy modes produces a logarithmic divergence of the photon-number density. In contrast, the competition between parametric amplification and photon loss in the dissipative steady state leads to an algebraic divergence, fundamentally altering the relation between photon-number resources
    and critical sensitivity. As shown in Fig.~\ref{fig:crossover}(b), the steady-state QFI
    exhibits nearly linear photon-resource scaling
    for different lattice sizes, consistent with
    the analytical prediction.

    \section{\label{sec:finite_frequency}FINITE-FREQUENCY EFFECTS}
    
    \begin{figure}
        \centering
        \includegraphics[width=\columnwidth]{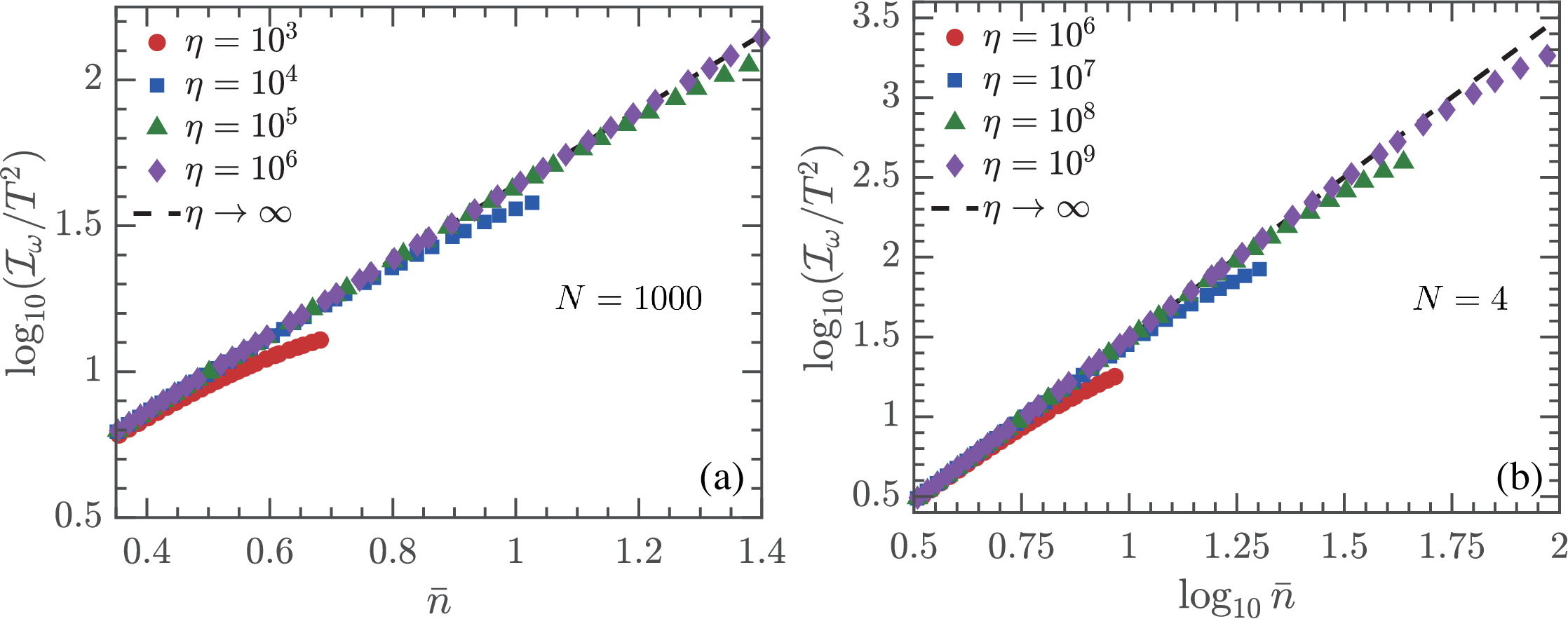}
        \caption{Ground-state QFI normalized by the preparation time, $\mathcal{I}_\omega/T^2$, as a function of the photon-number density $\bar{n}$ for different frequency ratios $\eta$. (a) Exponential scaling for $N=1000$ on a semilogarithmic scale. (b) Quadratic scaling for $N=4$ on a log-log scale. Symbols denote the numerical results for finite $\eta$, and dashed lines correspond to the limit $\eta\to\infty$. Other parameters are fixed at $J=-0.05\omega$ and $\gamma=0.1$.}
        \label{fig:finite-frequency}
    \end{figure}

     The ground-state scalings and their dissipative modifications obtained so far  assume  the large atomic-splitting limit ($\eta=\Delta/\omega\to \infty$). In realistic trapped-ion and circuit-QED implementations, however, $\eta$ is finite, and the leading  $1/\eta$ corrections may alter the metrological scaling.   To examine the robustness of the ground-state metrological scalings at finite frequency ratios, we retain the leading quartic correction in the elimination of the atomic degrees of freedom. The effective Hamiltonian reads
    \begin{equation}
        H_{\rm eff}^\prime
        =H_{\rm eff}+\frac{u}{4}\sum_j(a_j+a_j^\dagger)^4,
    \end{equation}
    where $u=4\omega g_1^4/\eta$ and $H_{\rm eff}$ is the quadratic Hamiltonian in the limit $\eta\to\infty$.
    
    For $J<0$, we separate the soft mode ($q=0$) from the remaining modes by writing $a_j+a_j^\dagger=(a_0+a_0^\dagger)/\sqrt{N}+\xi_j$, with $\sum_j\xi_j=0$. We retain the quartic term of the $q=0$ mode, treat the quadratic coupling between modes within the Hartree approximation, and approximate $\xi_j^4\simeq6\langle\xi_j^2\rangle\xi_j^2-3\langle\xi_j^2\rangle^2$, neglecting the cubic fluctuation term. Thus the effective Hamiltonian becomes
    \begin{equation}
        H_{\rm eff}^\prime\simeq H_0+
        \sum_{q\neq0}\widetilde{\epsilon}_q b_q^\dagger b_q,
    \end{equation}
    where $b_q$ denotes the Bogoliubov quasiparticle operator and the soft-mode Hamiltonian reads
    \begin{equation}
        \begin{aligned}
            H_0={}&\frac{A_0+R}{2}a_0^\dagger a_0
            +\frac{R-A_0}{4}(a_0^{\dagger 2}+a_0^2)\\
            &+\frac{u}{4N}(a_0+a_0^\dagger)^4.
        \end{aligned}
    \end{equation}
    Here, $A_q=\omega+2J\cos q$, $B_q=A_q-4\omega g_1^2$, $R=B_0+12uv_h$, and $\widetilde{\epsilon}_q=\sqrt{A_q\widetilde B_q}$, with $\widetilde B_q=B_q+12uv_h+6u\langle(a_0+a_0^\dagger)^2\rangle/N$ and $v_h=(2N)^{-1}\sum_{q\neq0}\sqrt{A_q/\widetilde B_q}$. The soft-mode ground state and hard-mode fluctuations are determined self-consistently through numerical diagonalization and Bogoliubov transformation, respectively.
    
    The photon-number density is obtained as $\bar n=N^{-1}\sum_q\langle a_q^\dagger a_q\rangle$, and the ground-state QFI reads
    \begin{equation}
        \begin{aligned}
            \mathcal{I}_\omega
            ={}&4\sum_{m>0}
            \frac{|\langle m|\partial_\omega H_0|0\rangle|^2}
            {(E_m-E_0)^2}\\
            &+\frac{1}{8}\sum_{q\neq0}
            \left(
            \frac{1}{A_q}
            -\frac{\partial_\omega\widetilde B_q}{\widetilde B_q}
            \right)^2,
        \end{aligned}
    \end{equation}
    where $|m\rangle$ and $E_m$ denote the eigenstates and eigenenergies of $H_0$, respectively. The derivatives with respect to $\omega$ are obtained by implicit differentiation of the self-consistency equations at fixed $g$, $\Delta$, and $J$.
    
    The local adiabatic preparation time is estimated as $T=(4\sqrt{2}/\gamma)\int_0^{s_f}\max_q\mathcal{M}_q\,ds/s$, where $s=g_1/g_{1c}$, $\mathcal{M}_0=[\sum_{m>0}|\langle m|\partial_s H_0|0\rangle|^2/(E_m-E_0)^4]^{1/2}$, and $\mathcal{M}_{q\neq0}=|\partial_s\widetilde B_q|/(8\sqrt{2}\widetilde B_q\widetilde{\epsilon}_q)$. As shown in Fig.~\ref{fig:finite-frequency}(a) and (b), the exponential ($N=1000$) and quadratic ($N=4$) scalings derived in Sec.~\ref{sec:QFI_ground} persist at finite $\eta$ over restricted ranges of photon-number density. Near the critical coupling of the quadratic theory, the quartic correction suppresses the metrological enhancement and limits the accessible photon-number density. Increasing $\eta$ extends the corresponding scaling regimes, with the analytical results recovered in the limit $\eta\to\infty$. These results demonstrate that the collective exponential enhancement can be retained beyond the large atomic-splitting limit.
    
    \section{Conclusion}
    \label{sec:conclusion}
    
    In summary, we have investigated critical quantum metrology in the one-dimensional RHM. By applying a SW transformation in the normal phase, we derive an effective quadratic bosonic Hamiltonian that enables an analytical characterization of the excitation spectrum, photon-number divergence, and QFI scaling. We show that the continuum of low-energy modes in the thermodynamic limit modifies the critical exponents and gives rise to distinct metrological scaling behaviors for different estimated parameters.
    
    Concretely, we examine ground-state metrology for two parameters, the cavity frequency $\omega$ and atomic level splitting $\Delta$. For ground-state metrology, the QFIs for estimating $\omega$ and   $\Delta$ diverge as $|g_{1c}-g_1|^{-2}$ at finite $N$, whereas in the thermodynamic limit they scale as $N|g_{1c}-g_1|^{-3/2}$. For $\omega$ estimation, the finite RHM retains HS with respect to the photon-number and time resources, with an additional $N$-fold enhancement over independent critical Rabi probes. Notably, the photon-resource dependence becomes exponential in the thermodynamic limit, yielding super-HS. In contrast, for $\Delta$ estimation, the time-resource scaling remains super-HS, but its exponent decreases from $4$ at finite $N$ to $3$ in the thermodynamic limit. In the absence of dissipation, these findings indicate that lattice collectivity enhances cavity-frequency estimation while weakening the metrological advantage for atomic-splitting estimation. At finite frequency ratios, the exponential and quadratic scalings for $\omega$ estimation persist over restricted ranges of photon-number density, which extend as the frequency ratio increases.
    
    Photon dissipation further modifies these resource scalings. For $\omega$ estimation, the exponential photon-resource enhancement is replaced by scaling linear in the photon number, corresponding to SQL,  for both finite $N$ and in the thermodynamic limit. For $\Delta$ estimation, the time-resource scaling changes from HS at finite $N$ to sub-HS in the thermodynamic limit, with the exponent decreasing from $2$ to $3/2$. Thus, photon dissipation eliminates the collective exponential enhancement found in ground-state metrology while retaining parameter-dependent scaling.
    
    These findings demonstrate how the interplay between quantum criticality and lattice collectivity governs metrological scaling under parameter-specific resource constraints. The resulting metrological enhancement is further modified by finite frequency ratios and photon loss. Our results provide a theoretical framework for critical quantum metrology in the RHM, a typical light–matter lattice model, motivating further investigations of quantum sensing in superconducting circuits and trapped-ion platforms.
    
    \section*{Acknowledgment}
	   This work is supported by the National Key  R\&D Program of China under Grant No. 2024YFA1408900 and the National Natural Science Foundation of China under Grant No. 92565201.

    \appendix
	\section{\label{appendix A}ANALYTICAL SOLUTIONS FOR RHM}
    In this section, we derive the effective Hamiltonian of the RHM in both the NP and SRP and provide an analytical characterization of the SRT. We apply the SW transformation with the unitary operator $U=\exp[-ig_1\sqrt{\omega/\Delta}\sum_n\sigma_n^y(a_n^\dagger+a_n)]$, where $g_1=g/\sqrt{\omega\Delta}$ is the rescaled coupling strength. In the frequency limit $\Delta/\omega\to\infty$, we retain terms up to second order in $g_1$, the transformed Hamiltonian $H^\prime=U^\dagger H U$ describes decoupled spin and cavity degrees of freedom. Projecting $H^\prime$ onto the spin-down subspace $\ket{\dots\downarrow\downarrow\downarrow\dots}$ yields
    \begin{equation}
        \begin{aligned}
            H_{\mathrm{NP}}^{\downarrow}
            &=\sum_{n=1}^{N}\left[
            (\omega-2\omega g_1^2)a_n^\dagger a_n
            -\omega g_1^2(a_n^2+a_n^{\dagger2})
            \right]\\
            &\quad +J\sum_{\langle n,m\rangle}
            (a_n^\dagger a_m+a_m^\dagger a_n)+E_0,
        \end{aligned}
    \end{equation}
    where the constant energy is $E_0=N[-\Delta/2-\omega g_1^2]$. This reproduces Eq.~\eqref{eq:NP_hamiltonian} in the main text.
    
    Introducing the Fourier transformation $a_n=\sum_q e^{inq}a_q/\sqrt{N}$, we obtain the effective Hamiltonian in momentum space,
    \begin{equation}
            H_{\mathrm{NP}}^{\downarrow}
            =\sum_q[
            \omega_q a_q^\dagger a_q
            -\omega g_1^2(a_q a_{-q}
            +a_q^\dagger a_{-q}^\dagger)
            ]+E_0,
    \end{equation}
    which corresponds to Eq.~\eqref{eq:NP_momentum} in the main text, with the photon dispersion $\omega_q=\omega-2\omega g_1^2+2J\cos q$. To diagonalize the Hamiltonian, we perform the squeezing transformation $S^\dagger H_{\mathrm{NP}}^\downarrow S$ with $S=\prod_q\exp[\frac{\lambda_q}{2}(a_q^\dagger a_{-q}^\dagger-a_q a_{-q})]$. The coefficient of the squeezing terms in the transformed Hamiltonian is $\xi_q=\omega_q\sinh\lambda_q\cosh\lambda_q-\omega g_1^2(\sinh^2\lambda_q+\cosh^2\lambda_q)$. Imposing $\xi_q=0$ yields the squeezing parameter $\lambda_q=\frac{1}{4}\ln[(\omega_q+2\omega g_1^2)/(\omega_q-2\omega g_1^2)]$. The diagonal Hamiltonian then reads $H_{\mathrm{NP}}^{\downarrow}=\sum_q\varepsilon_q\tilde{a}_q^\dagger\tilde{a}_q+E_g$, with the excitation spectrum $\varepsilon_q=\sqrt{\omega_q^2-4\omega^2g_1^4}$, and the ground-state energy $E_g=-N(\Delta+\omega)/2+\sum_q\varepsilon_q/2$. The condition $\varepsilon_q=0$ gives the critical scaled coupling strength $g_{1c}(q)=\sqrt{(\omega^2+4\omega J\cos q+4J^2\cos^2q)/(\omega^2+2J\omega\cos q)}/2$. For $J<0$, the minimum critical coupling occurs at $q=0$, yielding $g_{1c}=\sqrt{1+2J/\omega}/2$.
    
\begin{figure}[t]
        \centering
        \includegraphics[width=\columnwidth]{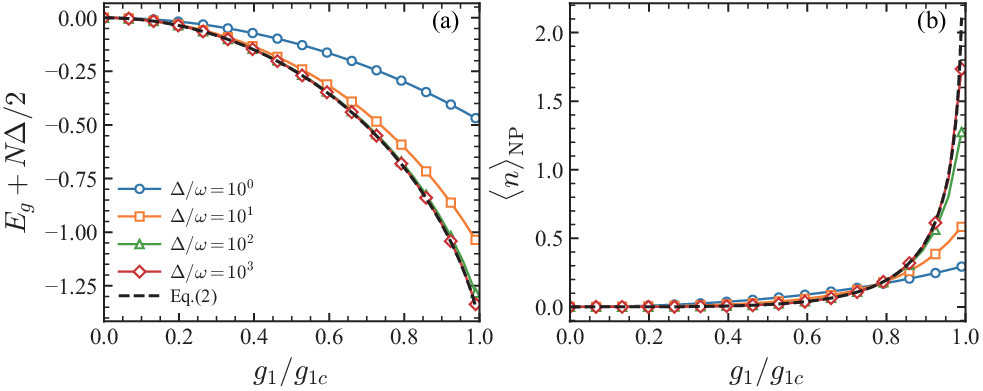}
        \caption{Numerical validation of the effective Hamiltonian in the NP for $N=4$. (a) Shifted ground-state energy $E_g+N\Delta/2$ and (b) total photon number $\langle n\rangle_{\mathrm{NP}}$ as functions of $g_1/g_{1c}$. Solid lines with different colors show exact diagonalization results for the full RHM Hamiltonian \eqref{eq:hamil_origin} at different $\Delta/\omega$, while the black dashed line shows the analytical result of the effective Hamiltonian \eqref{eq:NP_hamiltonian}. The other parameter is fixed at $J=-0.05\omega$.}
        \label{fig:validation}
    \end{figure}

    The validity of the effective Hamiltonian in Eq.~\eqref{eq:NP_hamiltonian} is examined by comparing its analytical predictions with exact diagonalization of full Hamiltonian in the NP regime. As shown in Fig.~\ref{fig:validation}(a), the shifted ground-state energy $E_g+N\Delta/2$ obtained from the full Hamiltonian converges to the analytical result as $\Delta/\omega$ increases. The total photon number $\langle n\rangle_{\mathrm{NP}}$ exhibits the same convergence in Fig.~\ref{fig:validation}(b), confirming that the effective Hamiltonian accurately captures the low-energy ground-state properties of the RHM in the NP regime.
    
    For $g_1>g_{1c}$, photons in each cavity become macroscopically populated, and the system enters the SRP. Owing to translational invariance and the ferromagnetic coupling $J<0$, the cavity operators are uniformly displaced as $a_n^\dagger\to b_n^\dagger+\alpha^*$ and $a_n\to b_n+\alpha$, where $\alpha=A+iB$. The resulting atomic Hamiltonian is $H_a=\sum_n[g(\alpha^*+\alpha)\sigma_n^x+\Delta\sigma_n^z/2]$, which is diagonalized in the rotated basis $\ket{\tilde{\uparrow}}=\cos\theta\ket{e}+\sin\theta\ket{g}$ and $\ket{\tilde{\downarrow}}=-\sin\theta\ket{e}+\cos\theta\ket{g}$, with $\tan2\theta=4gA/\Delta$. The renormalized atomic transition frequency is $\Delta^\prime=\sqrt{\Delta^2+16g^2A^2}$.
    
    Rewriting the Hamiltonian in the rotated atomic basis, with $\tau_z=(\Delta/\Delta^\prime)\sigma_z+(4gA/\Delta^\prime)\sigma_x$, yields
    \begin{equation}\label{eq:SR}
        \begin{aligned}
            H_{\mathrm{SR}}
            &=\sum_n\left[
            \omega b_n^\dagger b_n
            +\frac{\Delta^\prime}{2}\tau_n^z
            +g^\prime(b_n^\dagger+b_n)\tau_n^x
            \right]\\
            &\quad+J\sum_{\langle n,m\rangle}
            (b_n^\dagger b_m+b_m^\dagger b_n)
            +V_{\mathrm{off}}+E_g^\prime,
        \end{aligned}
    \end{equation}
    where $g^\prime=g\Delta/\Delta^\prime$. The displacement $\alpha$ is determined by requiring the linear bosonic terms in $V_{\mathrm{off}}$ to vanish in the rotated spin-down subspace, yielding $\omega\alpha-g\sin2\theta+2J\alpha=0$. It follows that $\alpha$ is real, with the nontrivial solutions
    \begin{equation}
        \alpha=\pm\sqrt{
        \frac{g^2}{(\omega+2J)^2}
        -\frac{\Delta^2}{16g^2}}.
    \end{equation}
    The condition $\alpha=0$ yields the critical coupling strength $g=\sqrt{\Delta(\omega+2J)}/2$, consistent with the result obtained from the excitation spectrum in the NP.
    
    The displacement $\alpha$ obtained above also eliminates the linear fluctuation terms. The effective Hamiltonian in the SRP can be obtained by following the same SW transformation and projection procedure. Up to an additive constant, we obtain
    \begin{equation}
        \begin{aligned}
            H_{\mathrm{SRP}}^\downarrow
            &=\sum_n\left[
            \omega b_n^\dagger b_n
            -\frac{g^{\prime2}}{\Delta^\prime}
            (b_n^\dagger+b_n)^2
            -\frac{\Delta^\prime}{2}
            \right]\\
            &\quad+J\sum_{\langle n,m\rangle}
            (b_n^\dagger b_m+b_m^\dagger b_n).
        \end{aligned}
    \end{equation}
    
    \begin{figure}[t]
        \centering
        \includegraphics[width=0.7\columnwidth]{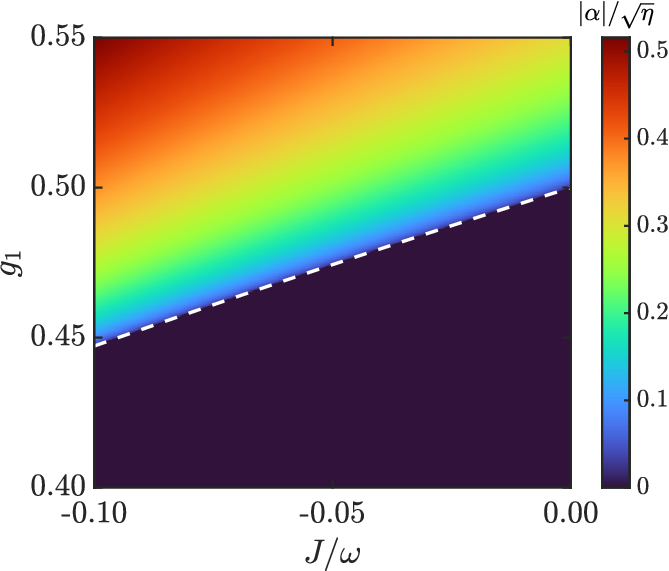}
        \caption{Ground-state phase diagram of the RHM in the $J/\omega$-$g_1$ parameter plane. The colormap represents the normalized order parameter $|\alpha|/\sqrt{\eta}$. The dashed line denotes the critical boundary determined by Eq.~\eqref{eq:critical_q}.}
        \label{fig:phase}
    \end{figure}
    
    Figure~\ref{fig:phase} shows the analytical ground-state phase diagram of the RHM in the $J/\omega$-$g_1$ parameter plane. The normalized order parameter $|\alpha|/\sqrt{\eta}$ vanishes in the NP and increases continuously from zero across the critical boundary, signaling spontaneous breaking of the $\mathbb{Z}_2$ symmetry and a second-order QPT.

    \section{\label{appendix B} ADIABATIC PREPARATION TIME}
    
     In this section, we estimate the time required to adiabatically prepare the ground state close to the critical point. Defining $A_q=\omega+2J\cos q$, the excitation spectrum and squeezing parameter of Eq.~\eqref{eq:NP_momentum} can be written as $\varepsilon_q=\sqrt{A_q(A_q-4\omega g_1^2)}$ and $\lambda_q=\frac14\ln[A_q/(A_q-4\omega g_1^2)]$, respectively. For $J<0$, the lowest excitation mode is located at $q=0$. Using $A_0=\omega+2J=4\omega g_{1c}^2$ and defining $s=g_1/g_{1c}$, we have $\varepsilon_0=A_0\sqrt{1-s^2}$ and $\lambda_0=-\frac14\ln(1-s^2)$.
    
    We let $s$ vary in time with the velocity $v(s)=ds/dt$. The instantaneous eigenstates of the critical mode are squeezed Fock states $\ket{n_s}=S[\lambda_0(s)]\ket{n}$. Since $S^\dagger\partial_sS=(\partial_s\lambda_0)(a_0^{\dagger2}-a_0^2)/2$, one obtains $\braket{n_s|\partial_s|0_s}=s\delta_{n,2}/[2\sqrt{2}(1-s^2)]$. Thus, the ground state is coupled at leading order only to the second excited state, with excitation energy $E_2-E_0=2\varepsilon_0$. The corresponding excitation amplitude is
    \begin{equation}
        \begin{aligned}
            &c_2(s)=-\frac{1}{2\sqrt{2}}\int_0^s\frac{s^\prime}{1-s^{\prime2}}e^{iR(s^\prime)}ds^\prime,\\
            &R(s)=2\int_0^s\frac{\varepsilon_0(s^\prime)}{v(s^\prime)}ds^\prime.
        \end{aligned}
        \label{eq:adiabatic_c2}
    \end{equation}
    
    Using $R^\prime(s)=2A_0\sqrt{1-s^2}/v(s)$ and integrating Eq.~\eqref{eq:adiabatic_c2} by parts, the leading excitation probability in the adiabatic limit is
    \begin{equation}
        P_{\mathrm{ex},0}\simeq |c_2|^2\simeq\frac{v^2(s)s^2}{32A_0^2(1-s^2)^3}.
        \label{eq:adiabatic_probability}
    \end{equation}
    To keep the excitation probability small during the evolution, we choose $v(s)=\gamma A_0(1-s^2)^{3/2}$, where $\gamma\ll1$. This gives $P_{\mathrm{ex},0}\simeq\gamma^2s^2/32\leq\gamma^2/32$.
    
    We further examine the adiabatic condition for arbitrary momentum modes. For each independent normal mode $q$, the excitation energy and squeezing parameter are $\varepsilon_q(s)=\sqrt{A_q(A_q-A_0s^2)}$ and $\lambda_q(s)=\frac14\ln[A_q/(A_q-A_0s^2)]$, respectively. Following the same adiabatic perturbation procedure, the leading excitation probability is
    \begin{equation}
            P_{\mathrm{ex},q}\simeq\frac{v^2(s)A_0^2s^2}{32A_q(A_q-A_0s^2)^3}
        \label{eq:adiabatic_all_modes}
    \end{equation}
    For $J<0$, we have $A_q\geq A_0$ and $A_q-A_0s^2\geq A_0(1-s^2)$, which imply $P_{\mathrm{ex},q}\lesssim P_{\mathrm{ex},0}\leq\gamma^2/32$ at leading adiabatic order. Therefore, the critical mode $q=0$ imposes the most restrictive mode-resolved adiabatic condition.
    
    The corresponding preparation time is
    \begin{equation}
        T_{\rm ss}=\int_0^{s_f}\frac{ds}{v(s)}=\frac{s_f}{\gamma A_0\sqrt{1-s_f^2}}\sim\frac{1}{\gamma\varepsilon_0}.
        \label{eq:adiabatic_time}
    \end{equation}
    Near the critical point, defining $\delta=g_{1c}-g_1$, one has $\varepsilon_0^2\simeq32\omega^2g_{1c}^3\delta$, and therefore $T_{\rm ss}\sim\gamma^{-1}|g_{1c}-g_1|^{-1/2}$.
    
    \section{\label{appendix C} FOKKER-PLANCK EQUATION FOR NORMAL PHASE}
    
    In this section, we derive the FPE and its analytical steady-state solution in the NP. The correspondence between the master equation and the FPE is established through the Wigner representation, with the operator mappings $a\rho\rightarrow(\varsigma+\frac{1}{2}\partial_{\varsigma^*})W$, $a^\dagger\rho\rightarrow(\varsigma^*-\frac{1}{2}\partial_{\varsigma})W$, $\rho a\rightarrow(\varsigma-\frac{1}{2}\partial_{\varsigma^*})W$, and $\rho a^\dagger\rightarrow(\varsigma^*+\frac{1}{2}\partial_{\varsigma})W$, where $\varsigma=(x+ip)/\sqrt{2}$ denotes the phase-space variable and $W$ is the Wigner function. Substituting these mappings into the Lindblad superoperator yields $\mathcal{D}[a]\rho\rightarrow[\partial_x x+\partial_p p+\frac{1}{2}(\partial_x^2+\partial_p^2)]W$. The corresponding FPE for the NP in the $q$ subspace reads
    \begin{equation}
        \begin{aligned}
            &\partial_t W_q
            =-A_qp_q\partial_{x_q}W_q
            -(4\omega g_1^2-A_q)x_q\partial_{p_q}W_q\\
            &+\kappa(2W_q+x_q\partial_{x_q}W_q
            +p_q\partial_{p_q}W_q+\frac{1}{2}\partial_{x_q}^2W_q
            +\frac{1}{2}\partial_{p_q}^2W_q).
        \end{aligned}
        \label{eq:FPE}
    \end{equation}
    where $A_q=\omega+2J\cos q$. Owing to the linear drift and constant diffusion coefficients, the FPE admits a Gaussian solution, yielding the covariance dynamics in Eq.~\eqref{eq:covariance} of the main text.
    
    To solve the covariance dynamics analytically, we introduce the eigenmatrices of $B_qM_i+M_iB_q^T=\lambda_iM_i$, given by
    \begin{equation}\label{eq:eigenmatrices}
            M_0=\begin{pmatrix}
                0 & 1\\
                -1 & 0
            \end{pmatrix},\;
            M_1=\begin{pmatrix}
                s_q & 0\\
                0 & -\frac{1}{s_q}
            \end{pmatrix},\;
            M_{\pm}=\begin{pmatrix}
                s_q & \pm1\\
                \pm1 & \frac{1}{s_q}
            \end{pmatrix},
    \end{equation}
    where $s_q=\sqrt{A_q/(4\omega g_1^2-A_q)}$. The corresponding eigenvalues are $\lambda_0=\lambda_1=0$ and $\lambda_{\pm}=\pm2\sqrt{A_q(4\omega g_1^2-A_q)}$. Expanding the fixed point $\sigma^L=\sum_i c_i^L M_i$ and the covariance matrix $\sigma_q=\sum_i c_iM_i$ in the eigenmatrix basis $\{M_i\}$, we obtain $c_0^L=0$, $c_1^L=-\omega_q/(2r_q)$, and $c_{\pm}^L=\omega g_1^2/(2r_q)$, with $r_q=\sqrt{A_q(4\omega g_1^2-A_q)}$. The time evolution of the expansion coefficients is then given by $c_i(t)=[c_i(0)-(2\kappa/\tilde{\lambda}_i)c_i^L]e^{-\tilde{\lambda}_i t}+(2\kappa/\tilde{\lambda}_i)c_i^L$, where $\tilde{\lambda}_i=2\kappa-\lambda_i$. In the stable regime, the long-time limit $t\to\infty$ gives the steady-state coefficients $c_i^{\rm ss}=(2\kappa/\tilde{\lambda}_i)c_i^L$, yielding $c_0^{\rm ss}=0$, $c_1^{\rm ss}=-\omega_q/(2r_q)$, and $c_{\pm}^{\rm ss}=\kappa\omega g_1^2/[2r_q(\kappa\mp r_q)]$. Substituting these coefficients into the eigenmatrix expansion, we obtain the steady-state covariance matrix
    \begin{equation}
        \sigma_q^{\rm ss}=\frac{1}{2D_q}
        \begin{pmatrix}
            D_q+2\omega g_1^2A_q
            & 2\kappa\omega g_1^2\\
            2\kappa\omega g_1^2
            & D_q+2\omega g_1^2(4\omega g_1^2-A_q)
        \end{pmatrix},
    \end{equation}
    where $D_q=\kappa^2-A_q(4\omega g_1^2-A_q)$.

    \bibliography{main}
\end{document}